# Robust proton lattice therapy using translation-invariant optimization functions

Albin Fredriksson[1], Erik Engwall[1], Johan Sundström[1], Gian Guyer[2], Rémy Kinj[3], David Patin[2], Agnes Angerud[1]

1 RaySearch Laboratories, Stockholm, Sweden

2 Institute of Radiation Physics, Lausanne University Hospital and Lausanne University, Lausanne, Switzerland

3 Department of Oncology, Radio-Oncology Service, Lausanne University Hospital and Lausanne University, Switzerland and Faculty of Biology and Medicine, University of Lausanne, Lausanne, Switzerland

December 2026

## Abstract

**Background:** Intensity-modulated proton therapy (IMPT) may reduce normal tissue dose compared with volumetric-modulated arc therapy (VMAT) for lattice therapy, but range and setup uncertainties can compromise vertex coverage and the peak-to-valley dose ratio (PVDR). Conventional robust optimization protects fixed anatomical regions and tends to broaden vertices and increase the valley dose, whereas existing alternatives restrict which field may treat each vertex.

**Purpose:** To develop and evaluate an optimization approach for multifield IMPT lattice therapy that preserves the lattice dose pattern, rather than the anatomical location of each vertex, under range and setup uncertainties.

**Methods:** We introduce translation-invariant optimization functions, defined such that the lattice regions of interest (ROIs) remain fixed in treatment room coordinates under simulated patient translations. Two patients previously treated with single-fraction abdominal VMAT lattice therapy were replanned with five-field IMPT using translation-invariant, conventional robust, and non-robust optimization (21 scenarios: ±5 mm setup, ±3% density). All plans, including the clinical VMAT plans, were robustly evaluated over the same scenarios.

**Results:** Translation-invariant IMPT kept the mean vertex D95 at or above prescription in all evaluation scenarios (worst case 101.8% and 103.9% for patients 1 and 2), compared with 95.1%/94.9% for conventional robust and 74.2%/67.9% for non-robust IMPT. Relative to VMAT, it increased PVDR (6.1/6.3 vs 4.6/4.8) and reduced external mean dose by 62%/56%. Relative to conventional robust IMPT, it reduced external mean dose by 22%/29%. Non-robust IMPT had higher PVDR, but matching the worst-case coverage required scaling its dose by 1.35/1.47, giving maximum doses of 183–201% of prescription.

**Conclusions:** In two example cases, translation-invariant optimization enabled multifield IMPT lattice plans that preserved the lattice pattern under range and setup errors, with higher PVDR and lower external dose than VMAT and conventional robust IMPT.

# Introduction

Lattice therapy is a form of spatially fractionated radiation therapy (SFRT) in which multiple high-dose regions (“vertices”) are distributed within a larger treatment volume containing lower-dose regions (“valleys”). It has been investigated primarily for the treatment of bulky tumors, with promising results (Blanco Suarez et al. 2015; Duriseti et al. 2022; Ferini et al. 2022). A central dosimetric objective of lattice therapy is the preservation of a pronounced spatial dose heterogeneity, characterized by the peak-to-valley dose ratio (PVDR).

Lattice therapy is commonly delivered using volumetric-modulated arc therapy (VMAT). Intensity-modulated proton therapy (IMPT) provides an attractive alternative because of its ability to shape highly heterogeneous dose distributions while potentially reducing dose to surrounding healthy tissue (Li et al. 2026). However, proton dose distributions can be sensitive to range and setup uncertainties, making robust treatment planning particularly important. Recent studies of proton lattice therapy have shown that setup errors can alter the lattice dose pattern: neglecting setup uncertainty during optimization can degrade PVDR if setup errors occur, whereas conventional robust optimization may broaden the high-dose regions (Fan et al. 2026). Multifield optimization may further increase the sensitivity of lattice plans to setup uncertainties (Wei et al. 2026).

Several strategies have been proposed to address uncertainty in proton lattice therapy. Li et al. (2026) compared proton lattice therapy using conventional robust optimization with VMAT and reported dosimetric advantages for proton plans. Mossahebi et al. (2024) proposed a two-beam strategy in which most of the dose was delivered by a primary beam optimized without robustness, while a complementary beam was robustly optimized. Tong et al. (2026) used a multifield strategy in which each lattice vertex is assigned to a single field to reduce sensitivity to uncertainties.

The latter approaches reflect a distinction between conventional robust radiation therapy and lattice therapy: For conventional radiation therapy, robustness is generally defined as maintaining the dose distribution in the same anatomical regions despite uncertainty. In lattice therapy, however, preservation of the spatial dose pattern may be more important than preservation of the exact location of each vertex in the tumor. This motivates a formulation that preserves the lattice pattern while allowing its position within the tumor to change.

In this study, we introduce translation-invariant optimization functions for robust lattice therapy. Instead of evaluating lattice objectives in fixed anatomical regions of interest (ROIs), the proposed formulation uses scenario-dependent translated ROIs to preserve the lattice pattern in treatment room coordinates while allowing it to shift relative to the patient anatomy. The approach enables simultaneous robust optimization of multiple proton fields without assigning individual vertices to specific fields. We evaluate the method in two abdominal lattice cases and compare it with non-robust IMPT, conventionally robust IMPT, and the original clinical VMAT plans.

# Methods

Conventional robust optimization evaluates optimization functions in fixed anatomical ROIs across uncertainty scenarios. In the formulation proposed here, lattice functions are instead evaluated in scenario-dependent translated ROIs, prioritizing preservation of the lattice pattern and its PVDR characteristics over preservation of the exact anatomical locations of the vertices. We refer to these functions as translation-invariant because their spatial evaluation region remains fixed in treatment room coordinates when the patient is translated.

## Translation-invariant optimization function

We consider robust treatment plan optimization over a set of uncertainty scenarios $S$, where each scenario represents a combination of density scaling and setup shift. Let $s$ denote the uncertainty scenario and $u_s$ the corresponding patient setup displacement. To keep the lattice ROI fixed in treatment room coordinates, it is translated by $-u_s$ in patient coordinates. Thus, optimization functions for the lattice are evaluated in scenario-dependent ROIs that compensate for the setup displacement. Figure 1 illustrates the difference between conventional ROIs that move with the patient and lattice ROIs that remain fixed.

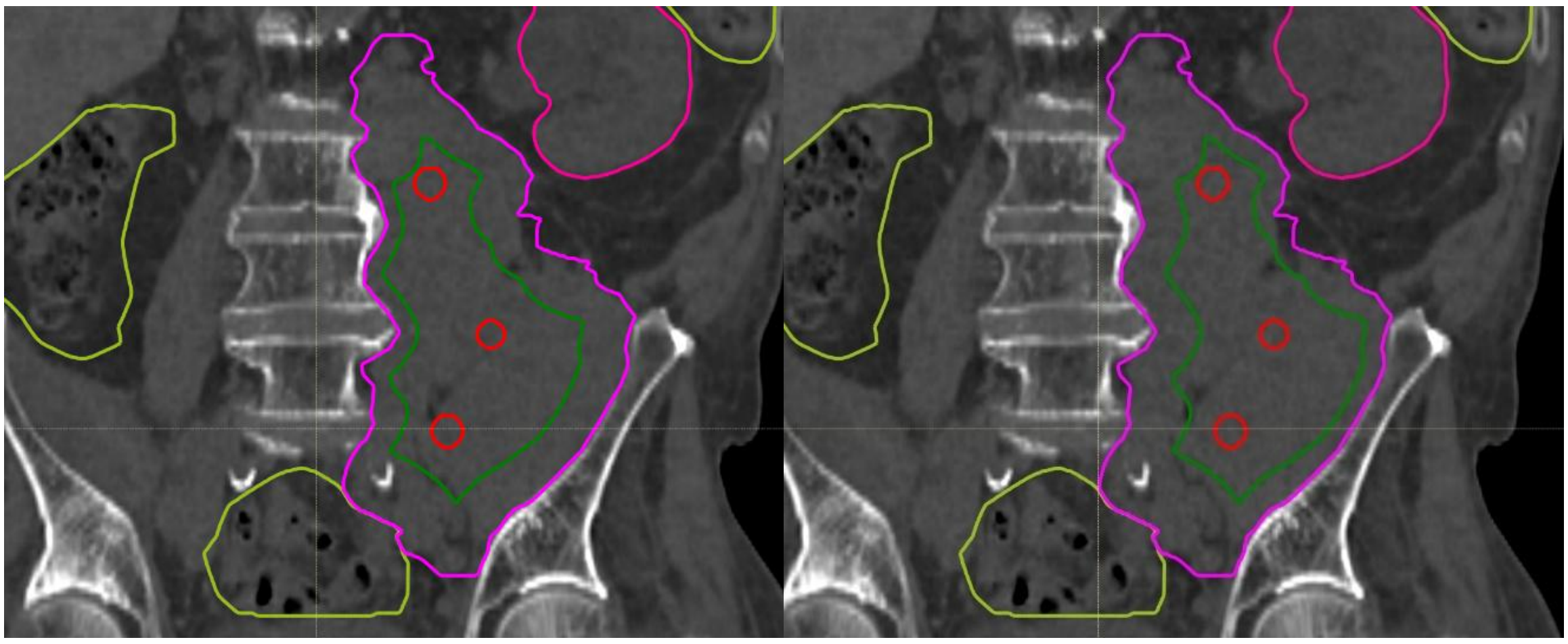

Figure 1. Schematic illustration of the translation-invariant lattice ROIs under setup uncertainty. Left panel: the patient is displaced to the left (right in figure). Right panel: patient is displaced to the right (left in figure). Conventional anatomical ROIs move with the patient, whereas the vertex ROIs (red) and lattice ROI (green) are translated in the opposite direction in patient coordinates to remain fixed in treatment room coordinates.

Let $R_0$ denote the set of voxel indices intersecting an ROI in the nominal scenario and let $r_i^{(0)}$ denote the fraction of the ROI volume contained within voxel $i$, normalized such that $\sum_{i \in R_0} r_i^{(0)} = 1$. For uncertainty scenario $s$, the ROI is translated by the setup compensation $-u_s$. Let $r_i^{(s)}$ denote the corresponding relative volumes of the translated ROI and let $R_s = \{i: r_i^{(s)} > 0\}$. For a uniform dose objective with prescribed dose $D$, the proposed translation-invariant objective is

$$f(x; s) = \sum_{i \in R_s} r_i^{(s)} (d_i(x; s) - D)^2,$$

where, $d_i(x; s)$ denotes the dose to voxel $i$ in scenario $s$ for optimization variables $x$ (spot weights for protons).

The dose is thus evaluated at the patient-relative location that compensates for the setup displacement. To simplify presentation, setup displacements are here assumed to be integer multiples of the dose grid spacing. For displacements that do not coincide with the dose grid, the dose at the translated voxel can instead be evaluated using interpolation.

The same approach can be applied to other ROI-based optimization functions by evaluating dose in the scenario-dependent translated ROI. In this study, translation-invariant functions were used for minimum dose, maximum dose, and maximum dose–volume histogram (DVH) objectives.

Translation-invariant and conventional robust objectives can be combined within the same optimization problem. For example, robustness can be formulated differently for the lattice and for surrounding organs at risk (OARs): the lattice functions are translation-invariant to preserve the spatial dose pattern, whereas OAR functions use conventional robustness to maintain protection under uncertainty.

The full optimization problem can be written as

$$\min_{x} \left( \sum_{k \in I_{\mathrm{nom}}} f_k(x) + \max_{s \in S} \left( \sum_{k \in I_{\mathrm{rob}}} f_k(x; s) + \sum_{k \in I_{\mathrm{TI}}} f_k(x; s) \right) \right),$$

where $I_{\mathrm{nom}}$, $I_{\mathrm{rob}}$, and $I_{\mathrm{TI}}$ denote the index sets of objective constituents handled nominally, with conventional robustness, and using translation-invariant robustness, respectively. Conventional and translation-invariant robustness differ only in the scenario-dependent voxel sets and voxel weights used in the objective functions.

## Computational study

The proposed optimization functions were implemented in a research version of the RayStation v2026 (RaySearch Laboratories, Stockholm, Sweden) treatment planning system. Proton plans were generated for two patients previously treated with single-fraction abdominal lattice therapy using VMAT. Patient 1 had eight spherical vertices with a diameter of 1.2 cm, a prescribed vertex dose of 14 Gy, and a lattice volume of 227 $cm^3$. Patient 2 had five spherical vertices with a diameter of 0.9 cm, a prescribed vertex dose of 16 Gy, and a lattice volume of 80 $cm^3$.

Four plans were evaluated for each patient: the original clinical VMAT plan, non-robust IMPT, conventionally robust IMPT, and IMPT using the proposed translation-invariant optimization functions. The three proton plans used the same beam arrangement and dose objectives. They differed in their handling of uncertainty during optimization.

All plans used the objectives of the original clinical VMAT plans: Each vertex was assigned a highly weighted minimum dose objective at the prescribed dose, a maximum dose objective at 125% of prescription, and a maximum DVH objective at 112.5% of prescription to 50% of the vertex volume. Dose fall-off objectives were also applied to promote a steep gradient outside the vertices. Maximum equivalent uniform dose objectives were used for the OARs. Except for robustness settings, the same objective functions and weights were used for all plans. When robustness was used, it was applied to the vertex objectives.

For the robustly optimized proton plans, setup errors of ±5 mm along each of the three principal axes and density scaling values of −3%, 0%, and +3% were considered in the optimization, similar to previous studies (Mossahebi et al. 2024; Tong et al. 2026). The seven setup configurations (the nominal configuration and positive and negative shifts along each axis) were combined with the three density scaling values, yielding 21 uncertainty scenarios.

All proton plans used five coplanar fields with gantry angles of 0°, 45°, 90°, 135°, and 180°. Optimization comprised 100 iterations with a dose grid spacing of 0.3 cm, followed by 40 iterations with a spacing of 0.2 cm.

The original clinical VMAT plans used 10 MV flattening-filter-free beams. Patient 1 was treated using four arcs: two spanning 179°–320° and two spanning 181°–235°. Patient 2 was treated using two arcs spanning 0°–179°. Robust optimization was not used for these plans.

## Evaluation

Robustness was evaluated for the same uncertainty scenarios as for the robustly optimized plans. Thus, the evaluation assessed preservation of the lattice pattern within the prescribed uncertainty set rather than independent validation against previously unseen perturbations.

Proton evaluation doses were calculated using the Monte Carlo dose engine in RayStation (Janson et al. 2024), with a statistical uncertainty of 0.5%. VMAT evaluation doses were calculated using the collapsed-cone dose engine.

For evaluation, the spherical vertex ROIs and the lattice volume were translated opposite to the setup displacement so that they remained fixed in treatment room coordinates. The resulting metrics therefore assess preservation of the lattice pattern and its peak-to-valley characteristics, rather than preservation of vertex dose at fixed anatomical locations. In addition, the vertex ROIs were evaluated using conventional anatomical ROIs fixed relative to the patient.

The following metrics were included in the robustness evaluation: the mean D95 across the vertex spheres, PVDR, the fraction of the lattice volume receiving less than 3 Gy or 5 Gy, and the external mean dose. The mean vertex D95 was computed as

$$\overline{D}_{95} = \frac{1}{N} \sum_{k=1}^{N} D_{95,k},$$

where $N$ is the number of vertices and $D_{95,k}$ is the dose received by 95% of vertex $k$. The PVDR was defined as:

$$\text{PVDR} = \frac{\overline{D}_{95}}{\overline{D}_{\text{low}50\%}},$$

where $\overline{D}_{\text{low}50\%}$ denotes the mean dose to the lowest-dose 50% of voxels within the lattice volume. The lattice volume was defined as the region of permissible vertex center positions, obtained by contracting the target by 5 mm plus the vertex radius.

# Results

The planning strategies produced different trade-offs between vertex coverage, PVDR, the fraction of the lattice volume receiving low doses, and mean dose to the external ROI (Table 1 and Figure 2). The overall trends were similar in both patients.

Translation-invariant IMPT and VMAT maintained the most consistent vertex coverage when evaluated using vertex ROIs that stayed fixed in the treatment room coordinate system. For both patients, the mean vertex D95 remained at or above the prescription dose in all 21 evaluated scenarios for these two approaches. Conventional robust IMPT had higher mean vertex D95 values but greater variation across scenarios, whereas non-robust IMPT showed the largest variation and frequently fell below prescription.

Non-robust IMPT achieved the highest PVDR and the largest fractions of the lattice volume below 3 Gy and 5 Gy, but this came at the cost of substantial variation in vertex coverage. Translation-invariant IMPT provided the next-highest values for these metrics while maintaining vertex D95 above prescription across all evaluated scenarios. Conventional robust IMPT and VMAT produced lower PVDR and smaller low-dose fractions.

Mean dose to external tissue was lowest for non-robust IMPT, followed by translation-invariant IMPT and conventional robust IMPT. VMAT produced the highest external mean dose in both patients. Thus, translation-invariant IMPT retained much of the external-dose advantage of non-robust proton planning while providing more consistent vertex coverage across the evaluated scenarios.

When evaluated using conventional anatomical ROIs fixed relative to the patient, conventionally robust IMPT achieved the highest mean vertex D95 in both patients. However, it reached the prescription threshold in only 10/21 and 8/21 scenarios, respectively. Translation-invariant IMPT and VMAT met this threshold in 3/21 scenarios for each patient, despite meeting it in all 21 scenarios when evaluated using translated vertex ROIs.

Table 1. Dosimetric results evaluated over the 21 uncertainty scenarios (5 mm setup, 3% density). Values are mean ± standard deviation over scenarios unless stated otherwise. Vertex D95 is the mean of D95 over all vertices in a scenario, in % of the prescription dose (14 Gy for patient 1, 16 Gy for patient 2). Worst case denotes the lowest value over scenarios. Unless marked conv. eval., the vertex and lattice ROIs stayed fixed in the treatment room coordinate system (see Methods); conv. eval. denotes conventional evaluation with the vertex ROIs fixed in the patient coordinate system.

| Metric | IMPT | IMPT | IMPT | VMAT |
| --- | --- | --- | --- | --- |
| | Transl.-inv. robust | Conv. robust | Non-robust | Non-robust |
| Patient 1 | | | | |
| Vertex D95 (%) | 103.1 ± 0.7 | 105.3 ± 4.2 | 94.3 ± 9.2 | 102.5 ± 0.8 |
| Vertex D95, worst case (%) | 101.8 | 95.1 | 74.2 | 100.8 |
| Scenarios with vertex D95 ≥ 100% | 21/21 | 18/21 | 9/21 | 21/21 |
| Vertex D95, conv. eval. (%) | 79.4 ± 9.7 | 100.9 ± 3.5 | 79.1 ± 11.0 | 74.7 ± 11.8 |
| Vertex D95, conv. eval., worst case (%) | 73.2 | 97.9 | 66.0 | 63.0 |
| Scenarios with vertex D95 ≥ 100%, conv. eval. | 3/21 | 10/21 | 2/21 | 3/21 |
| PVDR | 6.06 ± 0.49 | 5.02 ± 0.36 | 8.28 ± 0.67 | 4.62 ± 0.02 |
| PVDR, worst case | 5.22 | 4.28 | 6.92 | 4.58 |
| Lattice volume < 3 Gy (%) | 32.5 ± 3.2 | 24.3 ± 2.7 | 50.9 ± 2.2 | 22.2 ± 0.5 |
| Lattice volume < 5 Gy (%) | 61.4 ± 1.3 | 48.6 ± 3.5 | 71.3 ± 2.4 | 54.9 ± 0.6 |
| Dmean External (cGy) | 13.6 ± 0.3 | 17.4 ± 0.4 | 11.1 ± 0.3 | 36.2 ± 0.3 |
| Dmean Bowel (cGy) | 11.1 ± 0.1 | 17.3 ± 0.2 | 10.9 ± 0.1 | 62.7 ± 0.6 |
| Dmean Kidney_L (cGy) | 25.0 ± 0.4 | 27.0 ± 0.5 | 16.2 ± 0.3 | 56.0 ± 0.4 |
| Patient 2 | | | | |
| Vertex D95 (%) | 106.4 ± 1.4 | 109.4 ± 6.0 | 95.1 ± 10.9 | 102.4 ± 0.8 |
| Vertex D95, worst case (%) | 103.9 | 94.9 | 67.9 | 101.2 |
| Scenarios with vertex D95 ≥ 100% | 21/21 | 19/21 | 9/21 | 21/21 |
| Vertex D95, conv. eval. (%) | 81.6 ± 10.8 | 101.5 ± 5.4 | 82.5 ± 12.4 | 70.5 ± 12.8 |
| Vertex D95, conv. eval., worst case (%) | 73.4 | 97.6 | 64.5 | 61.2 |
| Scenarios with vertex D95 ≥ 100%, conv. eval. | 3/21 | 8/21 | 2/21 | 3/21 |
| PVDR | 6.31 ± 0.41 | 4.45 ± 0.33 | 7.05 ± 0.77 | 4.75 ± 0.03 |
| PVDR, worst case | 5.50 | 3.77 | 5.28 | 4.68 |
| Lattice volume < 3 Gy (%) | 27.8 ± 2.5 | 13.4 ± 1.2 | 41.6 ± 2.0 | 16.5 ± 0.2 |
| Lattice volume < 5 Gy (%) | 54.8 ± 2.8 | 36.2 ± 3.6 | 67.8 ± 2.8 | 48.1 ± 0.9 |
| Dmean External (cGy) | 11.7 ± 0.3 | 16.5 ± 0.5 | 10.6 ± 0.3 | 26.7 ± 0.2 |
| Dmean Bowel (cGy) | 5.1 ± 0.1 | 8.0 ± 0.2 | 5.3 ± 0.1 | 12.9 ± 0.1 |
| Dmean Kidney_L (cGy) | 78.3 ± 1.3 | 94.5 ± 1.5 | 60.4 ± 1.2 | 116.5 ± 0.4 |

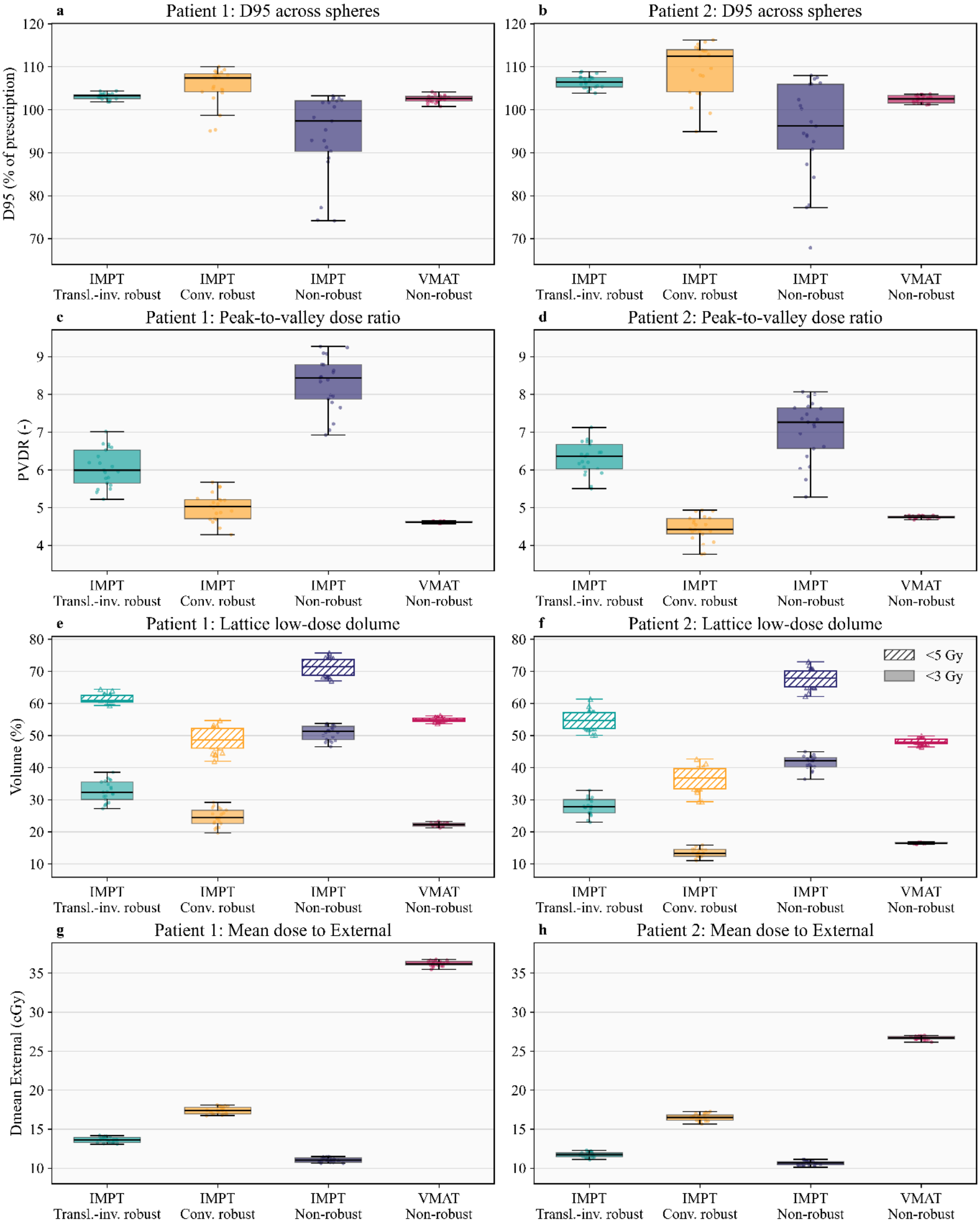

Figure 2. Dosimetric comparison of the four planning approaches. Results are shown for translation-invariant IMPT, conventionally robust IMPT, non-robust IMPT, and the original clinical VMAT plans. The mean D95 across the vertex spheres, PVDR, the fraction of the lattice volume receiving less than 3 Gy or 5 Gy, and the external mean dose were evaluated over the 21 setup and density uncertainty scenarios for each plan. The vertex and lattice ROIs stayed fixed in the treatment room coordinate system (see Methods).

Figures 3 and 4 show the range of DVHs across the evaluated uncertainty scenarios. The non-robust IMPT plans showed the greatest variation in vertex dose, followed by conventional robust IMPT. Translation-invariant IMPT and VMAT showed narrower DVH bands, consistent with their more stable vertex $D_{95}$ values.

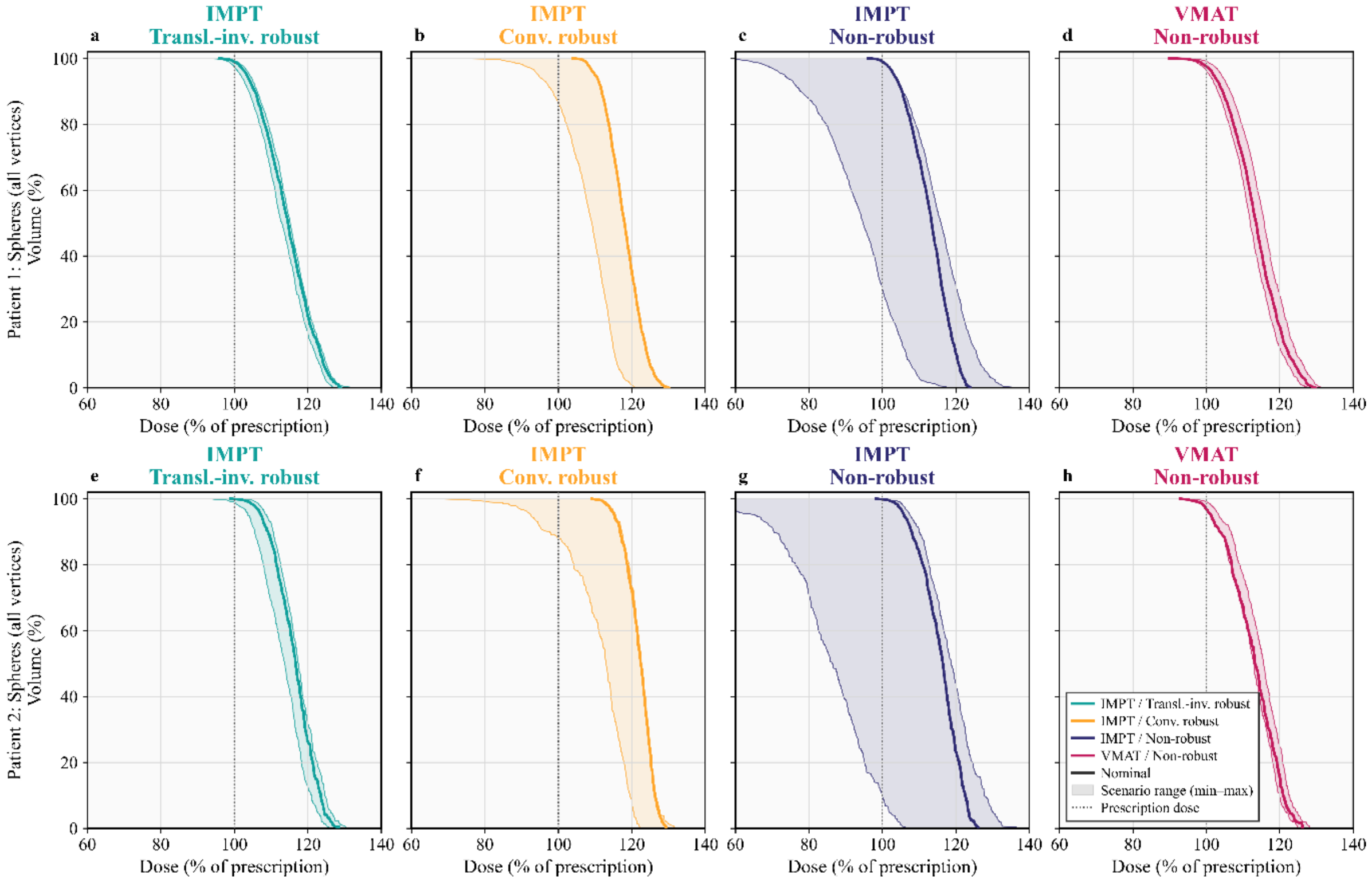

Figure 3. Vertex DVH bands across uncertainty scenarios. The bands show the variation in DVHs across the 21 setup and density scenarios for translation-invariant IMPT, conventionally robust IMPT, non-robust IMPT, and the original clinical VMAT plans. The width of each band represents the variation in the dose distribution across scenarios. The vertex ROIs stayed fixed in the treatment room coordinate system (see Methods).

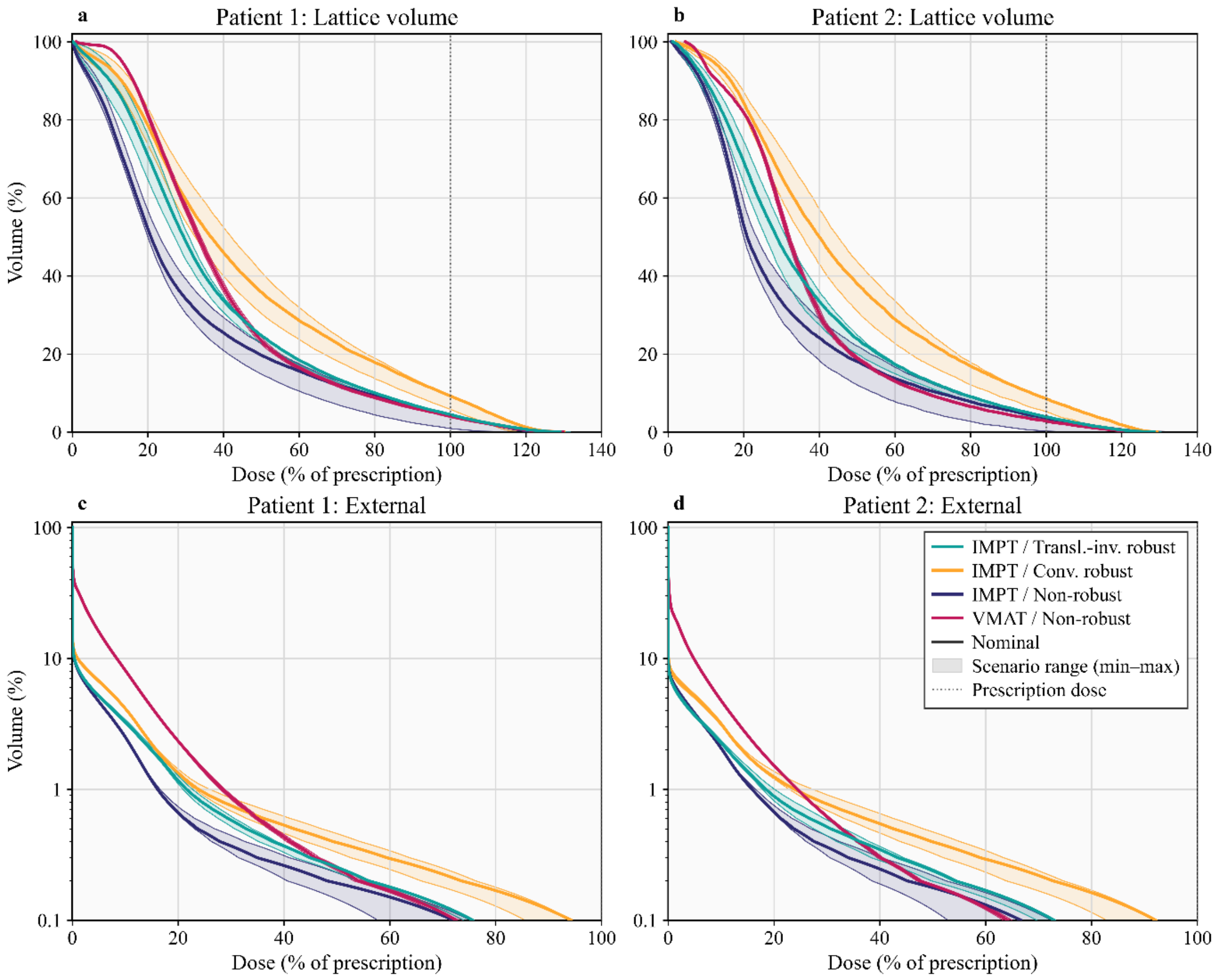

Figure 4. Lattice volume and external DVH bands across uncertainty scenarios. The bands show the variation in DVHs across the 21 setup and density scenarios for translation-invariant IMPT, conventionally robust IMPT, non-robust IMPT, and the original clinical VMAT plans. The width of each band represents the variation in the dose distribution across scenarios. Note that the plot for the external uses a log-scale on the y-axis. The lattice ROIs stayed fixed in the treatment room coordinate system (see Methods).

Figure 5 shows the dose distributions and line doses for patient 1. Patient 2 had similar characteristics (not shown). Conventional robust optimization broadened the vertices by about 6 mm at the prescription level and raised the valley dose. The translation-invariant plan retained vertex widths close to those VMAT, and with lower valley doses. VMAT showed higher dose outside the lattice.

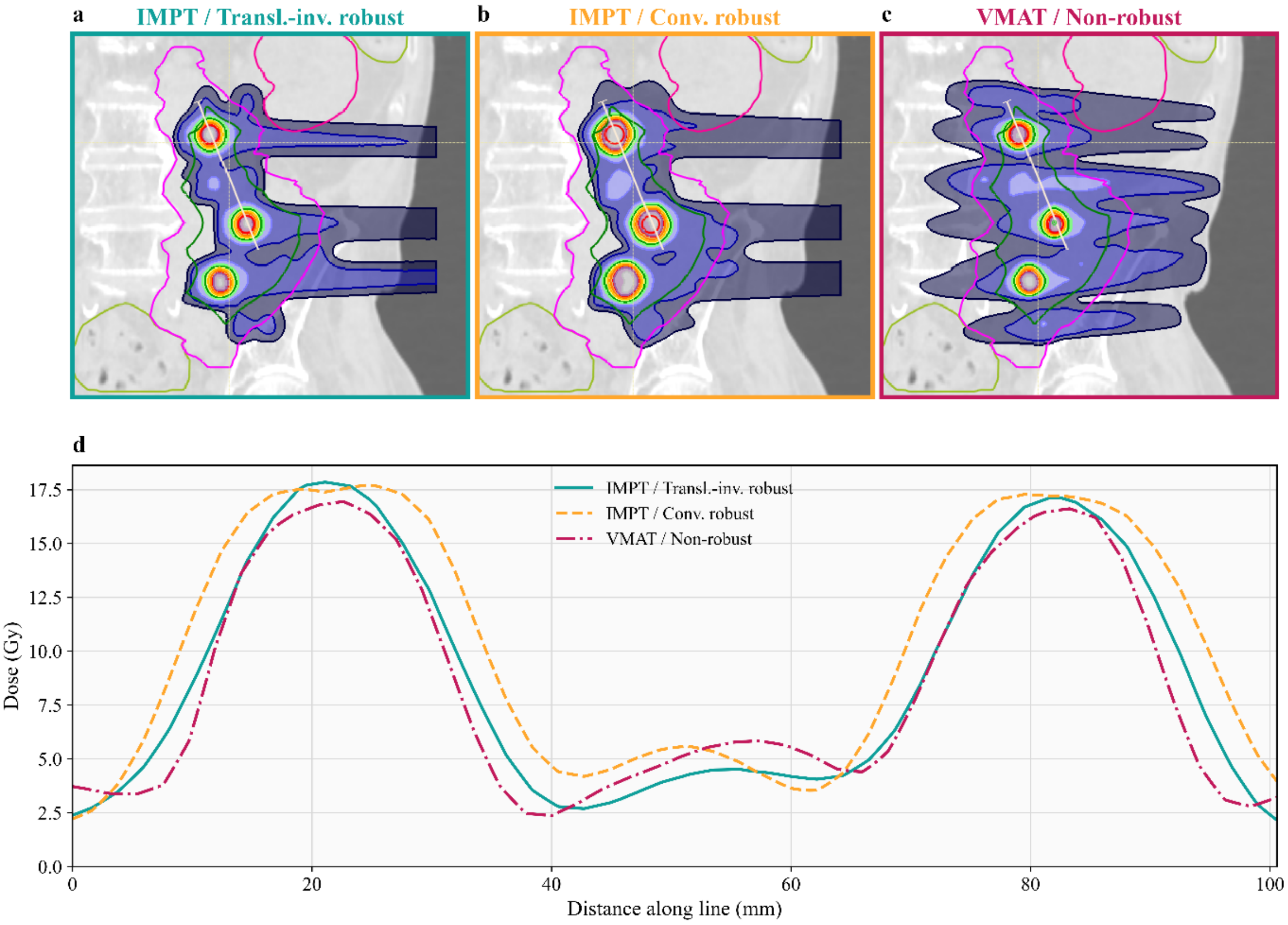

Figure 5. Dose distributions and line doses for patient 1. Panels (a)–(c) show coronal 2D dose distributions for the indicated planning approaches. Panel (d) shows the corresponding line doses along the lines marked in the upper panels. The line doses illustrate the spatial dose pattern across the lattice vertices and the valley between them.

# Discussion

In two abdominal lattice cases, translation-invariant optimization enabled multifield IMPT to preserve vertex coverage under range and setup errors while improving PVDR, lattice low-dose-volume, and integral dose compared with conventional robust IMPT and VMAT. Non-robust IMPT achieved the highest PVDR but frequently failed to maintain vertex coverage. Scaling its dose to achieve robust vertex coverage required increasing the dose by a factor of 1.35 for patient 1 and 1.47 for patient 2, leading to external mean doses of 14.9 and 15.7 cGy, between those of translation-invariant and conventional robustness, and max doses at 183-201% of the prescription. Overall, translation-invariant IMPT provided a more balanced trade-off between vertex coverage, dose heterogeneity, and external dose in the two cases studied.

The clinical VMAT plans maintained robust lattice metrics when evaluated using the translated ROIs but frequently failed when evaluated using conventional anatomical

ROIs fixed relative to the patient. This suggests that the proposed definition of lattice pattern robustness is already implicitly used in VMAT lattice treatments.

Previous approaches to robust proton lattice planning have controlled the contribution of individual fields to the lattice vertices (Mossahebi et al. 2024; Tong et al. 2026). In contrast, the proposed method imposes the desired robustness through the optimization functions themselves, allowing the optimizer to determine the relative contribution of each field.

The present study evaluated only five-field IMPT plans. For a vertex delivered by a single field, a setup shift along the beam direction can leave the dose to that vertex nearly unchanged. In that case, maintaining coverage of the room-fixed vertex ROI across setup scenarios may lead to an unnecessary extension of the high-dose region along the beam direction. It remains to be explored whether this is the case for plans with few fields.

Although the translation-invariant optimization functions as presented in this study allows for a simple workflow, a similar planning concept can already be implemented in treatment planning systems that support robust optimization with respect to multiple CTs and scenario-specific structures: by creating additional CTs where the patient is shifted in different directions, but where the contours of the vertices are shifted back to keep constant relative to the isocenter.

There are several limitations in the present study. First, the method was evaluated in only two patient cases, both involving single-fraction abdominal lattice treatments, and this study should therefore be regarded as a proof of concept. Additional anatomical sites, lattice geometries, and treatment prescriptions are required to assess generalizability. Second, the present evaluation considered the specified setup and density uncertainties only. Other sources of uncertainty, including anatomical deformation and interfractional motion, were not investigated. Third, because the proposed robustness definition permits the lattice vertices to move relative to the patient anatomy, the implications of this behavior for fractionated treatments require further investigation.

# Conclusion

We introduced translation-invariant optimization functions for robust proton lattice therapy. By translating lattice ROIs opposite to the patient setup displacement, the method preserves the lattice pattern in treatment room coordinates while allowing its position relative to the patient anatomy to change. In two abdominal cases, translation-invariant IMPT maintained vertex coverage across the evaluated uncertainty scenarios while achieving higher PVDR and larger low-dose fractions than conventional robust IMPT and VMAT, with lower mean dose to external tissue. The method therefore offers an alternative robustness formulation that prioritizes preservation of the spatial lattice pattern over preservation of the exact anatomical locations of individual vertices. Further studies involving more patients, additional uncertainty sources, and fractionated treatments are needed to assess its generalizability and clinical implications.

# References

Blanco Suarez, Jesus Manuel, Beatriz E. Amendola, Naipy Perez, Marco Amendola, and Xiaodong Wu. 2015. “The Use of Lattice Radiation Therapy (LRT) in the Treatment of Bulky Tumors: A Case Report of a Large Metastatic Mixed Mullerian Ovarian Tumor.” *Cureus*. doi:10.7759/cureus.389.

Duriseti, Sai, James A. Kavanaugh, Jeff Szymanski, Yi Huang, Franco Basarabescu, Aadel Chaudhuri, Lauren Henke, Pamela Samson, Alexander Lin, Clifford Robinson, and Matthew B. Spraker. 2022. “LITE SABR M1: A Phase I Trial of Lattice Stereotactic Body Radiotherapy for Large Tumors.” *Radiotherapy and Oncology* 167:317–22. doi:10.1016/j.radonc.2021.11.023.

Fan, Xiaoying, Shuting Wang, Weijie Li, Zejun Jiang, Jingfen Yang, Zhihui Dou, Ruozheng Wang, Yong Yin, and Tianyuan Dai. 2026. “Proton Lattice Radiotherapy for Large Lung Tumors: Effects of Robust Optimization and Tumor Motion.” *Physics in Medicine & Biology* 71(13):135009. doi:10.1088/1361-6560/ae7f68.

Ferini, Gianluca, Silvana Parisi, Sara Lillo, Anna Viola, Fabio Minutoli, Paola Critelli, Vito Valenti, Salvatore Ivan Illari, Anna Brogna, Giuseppe Emmanuele Umana, Giacomo Ferrantelli, Gabriele Lo Giudice, Chiara Carrubba, Valentina Zagardo, Anna Santacaterina, Salvatore Leotta, Alberto Cacciola, Antonio Pontoriero, and Stefano Pergolizzi. 2022. “Impressive Results after ‘Metabolism-Guided’ Lattice Irradiation in Patients Submitted to Palliative Radiation Therapy: Preliminary Results of LATTICE_01 Multicenter Study.” *Cancers* 14(16):3909. doi:10.3390/cancers14163909.

Janson, Martin, Lars Glimelius, Albin Fredriksson, Erik Traneus, and Erik Engwall. 2024. “Treatment Planning of Scanned Proton Beams in RayStation.” *Medical Dosimetry* 49(1):2–12. doi:10.1016/j.meddos.2023.10.009.

Li, Yuting, Rachael M. Martin-Paulpeter, Christine V. Chung, Miguel A. Aguilar, Carlos A. Matias, Adrian Delgado, Saurabh S. Nair, Laurence E. Court, Luis Perles, Narayan Sahoo, Ronald X. Zhu, Falk Poenisch, David B. Flint, Gabriel O. Sawakuchi, Sam Beddar, Eugene Koay, Jamie S. Baker, Ethan B. Ludmir, and Joshua S. Niedzielski. 2026. “Novel Pencil-Beam Scanning Proton Lattice Radiation Therapy for the Treatment of Bulky Liver Cancer: Dosimetric Comparison with VMAT-Lattice Radiotherapy.” *Frontiers in Oncology* 15:1731259. doi:10.3389/fonc.2025.1731259.

Mossahebi, Sina, Jason K. Molitoris, Yannick Poirier, Jenna Jatczak, Baoshe Zhang, Pranshu Mohindra, Matthew Ferris, William F. Regine, and ByongYong Yi. 2024. “Clinical Implementation and Dosimetric Evaluation of a Robust Proton Lattice Planning Strategy Using Primary and Robust Complementary Beams.” *International Journal of Radiation Oncology*Biology*Physics* 120(4):1149–58. doi:10.1016/j.ijrobp.2024.06.009.

Tong, Xin, Ya-Nan Zhu, Nimita Shinde, Wangyao Li, Weijie Zhang, Chao Wang, Yuting Lin, and Hao Gao. 2026. “A Single-field-each-peak Optimization Method for Motion-robust Proton LATTICE Therapy.” *Medical Physics* 53(7):e70569. doi:10.1002/mp.70569.

Wei, Shouyi, Lee Xu, Hang Qi, Ajay Zheng, Milo Vermeulen, Annemarie Shepherd, Kaled Alektiar, Nancy Y. Lee, Richard Bakst, Chandan Guha, Pingfang Tsai, Minglei Kang, Xiaodong Wu, Irini Yacoub, Jehee Isabelle Choi, Arpit Chhabra, Charles B. Simone, and Haibo Lin. 2026. “Pencil Beam Scanning Proton Lattice Radiotherapy: Single-Field versus Multi-Field Optimization.” *Frontiers in Oncology* 15:1716722. doi:10.3389/fonc.2025.1716722.